\documentclass[12pt]{article}
\def\be{\begin{equation}} \def\ee{\end{equation}} \def\bea{\begin{eqnarray}}
\def\eea{\end{eqnarray}} \def\nnb{\nonumber}

\usepackage{graphicx}
\begin{document}

\hfill{December 20, 2026,\ \ \ {\tt isymSE1v1.6}}

\begin{center}
\vskip 10mm 

\noindent
{\Large\bf  
The $E1$ transition of 
	$^{12}$C($\alpha$,$\gamma$)$^{16}$O 
	in cluster effective field theory 
	revisited
}
\vskip 10mm 

\noindent
{\large 
Shung-Ichi Ando\footnote{mailto:sando@sunmoon.ac.kr}, 
\vskip 10mm
\noindent
{\it
Department of Display and Semiconductor Engineering
	and Research Center for Nano-Bio Science, 
Sunmoon University,
Asan, Chungnam 31460,
Republic of Korea
}
	}
\end{center}

\vskip 10mm

The $E1$ transition of $^{12}$C($\alpha$,$\gamma$)$^{16}$O 
at low energies is reexamined
in cluster effective field theory (EFT).  
While the $E1$ transition is highly suppressed between the initial and final 
isoscalar states, 
small isospin-breaking terms 
necessitate an additional subtraction scheme for the loop integrals
in the EFT calculation. 
In this work, we take the isospin
symmetry limit in the photon vertices, 
which renders the $E1$ transition amplitudes finite. 
To compensate for the omitted isospin-breaking terms, 
we introduce a shape factor for the $1_2^-$ resonant state of $^{16}$O 
into the coefficient of the contact photon vertex.  
Three parameters in the amplitudes 
are fitted to the experimental astrophysical $S$ factor data 
for the $E1$ transition of $^{12}$C($\alpha$,$\gamma$)$^{16}$O,
and the $S_{E1}$ factor is extrapolated to the Gamow-peak energy, 
$E_G=0.3$~MeV. 
We obtain $S_{E1}(0.3~\textrm{MeV})=89\pm 8$~keV b, 
which is approximately 50\%
larger than the previous cluster EFT estimate and agrees with 
recent $R$-matrix analyses. 

\newpage
\noindent
{\bf 1. Introduction}

Radiative $\alpha$ capture on $^{12}$C,
$^{12}$C($\alpha$,$\gamma$)$^{16}$O, is one of the fundamental reactions
for nuclear astrophysics~\cite{f-rmp84,rr-88,i-15}.
The reaction, along with the triple-$\alpha$ reaction, determines the 
carbon-oxygen ratio in the helium burning process in massive stars.
It plays a crucial role in the nucleosynthesis of heavy elements 
as well as the evolution and explosion of stars~\cite{j-16}. 
The cross section of $^{12}$C($\alpha$,$\gamma$)$^{16}$O, equivalently
the astrophysical $S$ factor, at the Gamow-peak energy,
$E_G=0.3$~MeV, however, is challenging to measure in an experimental
facility because of the Coulomb barrier. 
One needs to employ a 
theoretical framework to extrapolate the $S$ factor to $E_G$ by
fitting the model parameters to experimental data measured at 
a few MeV energies. 
Many experimental and theoretical studies have
been devoted to the reaction. 
Refer to Ref.~\cite{detal-rmp17} for a review and the references therein. 
Recently, a new constraint on the $S$ factor of 
$^{12}$C($\alpha$,$\gamma$)$^{16}$O has been reported by analyzing the 
pair-instability black hole mass gap in the LIGO-Virgo-KAGRA fourth 
transient catalog, yielding an $S$ factor of 
$268^{+195}_{-116}$~keV b~\cite{aetal-na26}.
The error bar of the $S$ factor is still significant, 
while we have reported a considerably smaller value of the $S$ factor as 
$S_{E1+E2}=101\pm 14$~keV b 
employing the framework of an effective field theory 
(EFT)~\cite{sa-prc19,sa-cpc25}.
Some issues remain in the EFT calculations, 
as discussed below,
and we investigate them in the study of 
the $E1$ transition of $^{12}$C($\alpha$,$\gamma$)$^{16}$O 
in the present work. 

An EFT for studying  a reaction 
can be constructed by choosing a scale that separates 
relevant low-energy degrees of freedom 
and irrelevant high-energy ones~\cite{w-physica79,bkm-ijmpe95,hkvk-rmp20}. 
One writes down an effective Lagrangian in terms of the 
relevant degrees of freedom at low energy satisfying the symmetry requirement
of the theory and expands the Lagrangian order by order
in powers of derivatives acting on the fields.
The irrelevant degrees of freedom at high energy are integrated out of the 
effective Lagrangian, 
and those contributions are embedded in the coefficients of 
the terms of the Lagrangian, which are practically determined by fitting to 
the experimental data. The theory provides us with a perturbative expansion 
scheme, due to the derivative expansion of the effective Lagrangian, 
in terms of $Q/\Lambda_H$ where $Q$ is the typical momentum scale 
in the reaction under study, and $\Lambda_H$ is the large scale to separate 
the low and high energy degrees of freedom in the theory.  
By truncating higher order terms, the reaction amplitudes can be
expressed in terms of a finite number of coefficients. 
This approach for the study of the nuclear reactions at low energies
has been developed as cluster EFT~\cite{sa-epja21} 
and applied to the studies of, e.g., 
elastic $p$-$^{12}$C scattering~\cite{ips-prc24}, 
radiative proton capture on $^{12}$C~\cite{tis-2609} 
and $^{15}$N~\cite{sao-sm22,sao-prc22}, 
elastic $n$-$^{16}$O scattering~\cite{sa-2607},
and $^{13}$C($\alpha$,$n$)$^{16}$O reaction~\cite{sa-prc26}. 
In previous works, we constructed an EFT for the $\alpha$-$^{12}$C
system at low energies and applied it to the study of 
the elastic $\alpha$-$^{12}$C 
scattering~\cite{sa-epja16,sa-prc18,sa-prc23,mpha-prc26},
$\beta$-delayed $\alpha$ emission from $^{16}$N~\cite{sa-epja21,pma-2608},
and the $E1$ and $E2$ transitions of 
$^{12}$C($\alpha$,$\gamma$)$^{16}$O~\cite{sa-prc19,sa-cpc25,sa-npa25}. 

The $E1$ transition is highly suppressed between the initial and 
final isoscalar states. 
A non-vanishing contribution may appear from the isospin 
breaking terms, 
such as the mass difference of 
neutron and proton~\cite{bkm-ijmpe95},
which is suppressed by the factor of $\Delta m_N/m_N\sim 10^{-3}$ where
$\Delta m_N$ is the $n$-$p$ mass difference, and $m_N$ is the nucleon mass. 
It is of the same order of magnitude as the $\alpha_E$ order radiative 
corrections, where $\alpha_E$ is the fine structure 
constant~\cite{aetal-plb04}. 
This suppression mechanism leads to the same order of magnitude 
for the $E1$ and $E2$ transition amplitudes of 
$^{12}$C($\alpha$,$\gamma$)$^{16}$O. 
When the leading-order transition mechanism is suppressed,
the strength of the reaction may not be easy to control. 
It is necessary to fit the parameters of the amplitudes to the 
experimental data.

In the previous work~\cite{sa-prc19}, 
the loop integrals for the photon vertices exhibit the log divergence, 
and it is renormalized by the coefficient of the contact photon vertex,
$h^{(1)}$. 
We found that the large contributions from the loop integrals 
remain even after the subtraction of the log-divergence terms.
An additional subtraction (or a large cancellation) 
of the large loop integral terms 
is required via
the renormalized contact photon vertex, $h_R^{(1)}$,
which is redefined to absorb the divergent terms.
Such large contributions from the loop integrals have been observed from the 
Coulomb self-energy terms 
in the study of elastic $\alpha$-$^{12}$C scattering.  
We needed to introduce two terms, the effective range
$r_0$ and the shape parameter $P_0$, to subtract contributions
that are one to two orders of
magnitude larger than the experimental phase shift datum
of the elastic $\alpha$-$^{12}$C scattering for $l=0$
at $E_\alpha = 2.6$~MeV where $E_\alpha$ is the alpha energy in the laboratory
frame~\cite{sa-prc18}. 
To completely reproduce the accurate phase shift data 
of the elastic $\alpha$-$^{12}$C scattering,
we need to introduce four parameters for each of the subthreshold and 
resonant states of $^{16}$O~\cite{sa-prc18,sa-prc23}, 
while only one coefficient of the photon
vertex was employed in the previous study of the $E1$ transition of 
$^{12}$C($\alpha$,$\gamma$)$^{16}$O~\cite{sa-prc19}. 
Two coefficients, \{$y^{(0)}$, $h_R^{(1)}$\}, where
$y^{(0)}$ is the coupling constant of the $s$-wave $\alpha$-$^{12}$C to the 
ground state of $^{16}$O vertex, in the $E1$ transition 
amplitudes were fitted to the $S_{E1}$ factor data, and 
the $S_{E1}$ factor was extrapolated to $E_G=0.3$~MeV, and we had
$S_{E1}(0.3~\textrm{MeV})=59\pm 2$~keV b.

In this work, we first take the isospin symmetry limit in the photon 
vertex to reduce the enhancement of the loop integrals due to the 
short-range contributions from Kummer's $U$ functions. 
Then, the loop integrals become finite, and 
their contributions become comparable to the experimental data 
of the $S_{E1}$ factor  
though it still depends on the overall factor $y^{(0)}$. 
To compensate for the isospin-breaking terms, we introduce a shape factor
in the coefficient of the photon vertex, $h^{(1)}$, for the resonant
$1_2^-$ state of $^{16}$O. 
Three coefficients \{$y^{(0)}$, $h^{(1)}$, $c_{11}$\} in the $E1$ 
transition amplitudes,
where $c_{11}$ is the coefficient of the shape factor,  
are fitted to the same data set of the $S_{E1}$ factor, 
and the $S_{E1}$ factor is extrapolated to $E_G$.  
We have $S_{E1}(0.3~\textrm{MeV})=89\pm 8$~keV b.
We compare it 
with the recent estimates of the $S_{E1}$ factor at $E_G$ in the literature
and find good agreement with the $R$-matrix analyses. 
We discuss the role of the shape factors in higher orders
and the experimental data of the $S_{E1}$ factor. 

The present work is organized as follows.
In Section 2, the effective Lagrangian for the $\alpha$-$^{12}$C system 
is briefly reviewed, and in Section 3, the $E1$ transition amplitudes
in the isospin symmetry limit are derived by introducing a shape factor 
of the $1_2^-$ resonant state of $^{16}$O. 
In Section 4, the numerical results are discussed.
In Section 5, we present the results and discussion of this work.

\vskip 2mm \noindent 
{\bf 2. Effective Lagrangian}

In this section, we briefly review the effective Lagrangian for this study. 
The effective Lagrangian of the $\alpha$-$^{12}$C system at low energies
may read~\cite{sa-prc19}
\bea
{\cal L} = {\cal L}_0 + {\cal L}_{int}\,,
\eea
where ${\cal L}_0$ is the Lagrangian for the non-relativistic kinetic terms
of free fields, and ${\cal L}_{int}$ is that 
for interactions and a counter term.
${\cal L}_0$ for the present study reads 
\bea
{\cal L}_0 &=& \phi_\alpha^* \left(
iD_0 + \frac{\vec{D}^2}{2m_\alpha}
\right)\phi_\alpha 
+ \phi_C^* \left(
iD_0 + \frac{\vec{D}^2}{2m_C}
\right) \phi_C 
\nnb \\ && 
+ \sum_{l=0}^1\sum_{n=0}^3 C_n^{(l)} d^{(l)\dagger} \left[
	iD_0 + \frac{\vec{D}^2}{2(m_\alpha +m_C)}
	\right]^n
d^{(l)} 
\,,
\eea
where $\phi_\alpha$ and $\phi_C$ are scalar fields for $\alpha$ and $^{12}$C,
respectively, and $d^{(l=0)}$ and $d^{(l=1)}_i$
are composite $^{16}$O fields of $\alpha$ and $^{12}$C 
for relative angular momenta $l=0,1$. 
$m_\alpha$ and $m_C$ are the masses of $\alpha$ and $^{12}$C. 
We suppressed the indices of the angular momentum states represented as 
Cartesian tensors in the above expression. 
Four constants, $C_n^{(l)}$, with $n=0,1,2,3$ for $l=1$ 
are the coupling constants which correspond to the effective range 
parameters and are fitted to the phase shift data of the elastic 
$\alpha$-$^{12}$C scattering~\cite{sa-prc18,sa-prc23}. 
We note that the $1/m$ terms of the composite fields vanish 
in the center-of-mass frame. 
In the present study, we treat $d^{(l=0)}$ as a source field to create
the ground state of $^{16}$O. 

The interaction Lagrangian reads 
\bea
{\cal L}_{int} &=& 
-\sum_{l=0}^1 y^{(l)}\left[
	d^{(l)\dagger} (\phi_\alpha O^{(l)}\phi_C) 
	+ (\phi_\alpha O^{(l)} \phi_C)^* d^{(l)}
	\right]
\nnb \\ && 
- h^{(1)}y^{(0)}y^{(1)} \left[
	({\cal O}^{(1)}_id^{(l=0)})^\dagger d^{(l=1)}_i + \textrm{H.c.}
	\right]
\,,
\eea
where $O^{(l)}$ are the relative angular momentum projection operators
of $\alpha$ and $^{12}$C for $l=0,1$. We suppressed the angular momentum 
indices in the above expression. One has
\bea
O^{(l=0)} &=& 1\,,
\ \ \ 
O^{(l=1)}_i = i \left(
\frac{\stackrel{\rightarrow}{D}_C}{m_C}
-\frac{\stackrel{\leftarrow}{D}_\alpha}{m_\alpha}
\right)_i\,, 
\ \ \ 
{\cal O}^{(l=1)}_i = i
\frac{\stackrel{\rightarrow}{D}_i}{m_O}\,,
\eea
where $m_O$ is the mass of $^{16}$O in the ground state.
As mentioned, 
$y^{(0)}$ is the coupling constant of the $s$-wave $\alpha$-$^{12}$C state
to the $^{16}$O ground-state vertex, 
which might be related to the ANC of the ground state of $^{16}$O
for the $\alpha$-$^{12}$C system.
$y^{(1)}$ is a redundant coefficient, which does not remain in the 
reaction amplitudes. 
$h^{(1)}$ is the coupling constant of the $O^*(1^-)\gamma O(0_1^+)$ contact 
vertex function, which is fixed by the experimental data.

\vskip 2mm \noindent 
{\bf 3. $E1$ transition amplitudes}

In this section, we derive the expression of the $E1$ transition 
amplitudes in the isospin symmetry limit.
\begin{figure}[t]
\begin{center}
  \includegraphics[width=10cm]{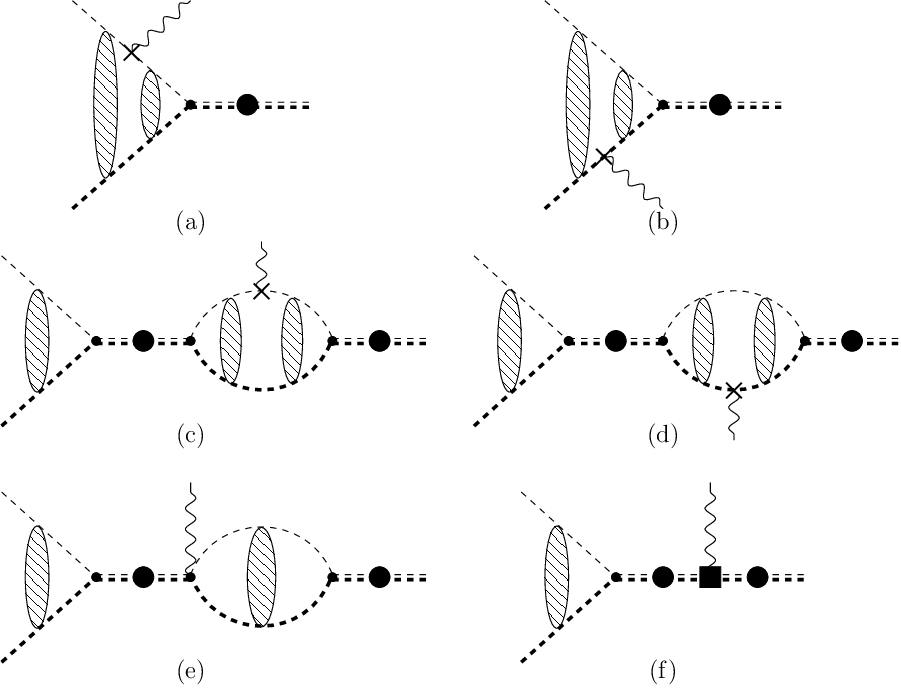}
\caption{
	Feynman diagrams of radiative $\alpha$ capture on $^{12}$C.
	A thin dashed line represents an $\alpha$ particle, and
	a thick dashed line a $^{12}$C. 
	A wavy line denotes an outgoing photon, and  
	a vertex with a cross is the photon vertex at the $1/m$ order. 
	A thin and thick dashed double line with a filled circle 
	in the final state denotes the final $^{16}$O in the ground state,
	and that in the intermediate state the dressed $^{16}$O 
	propagator for $l=1$. 
	An incoming shaded blob represents the $p$-wave initial Coulomb 
	wavefunction,
	and a shaded blob in the intermediate state the Coulomb 
	Green's function. 
	A filled rectangle denotes a contact interaction. 
	See Fig.~\ref{fig:propagator} as well. 
}
\label{fig:Cago2_diagrams}       
\end{center}
\end{figure}
In Fig.~\ref{fig:Cago2_diagrams}, 
Feynman diagrams for radiative $\alpha$ capture on $^{12}$C are depicted. 
\begin{figure}[t]
\begin{center}
  \includegraphics[width=11cm]{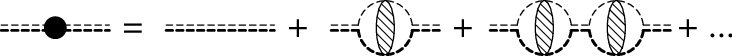}
\caption{
Diagrams for dressed $^{16}$O propagator.
	A thin and thick double dashed line with and without a filled circle
represent a dressed and bare $^{16}$O propagator, respectively.
	See the caption of Fig.~\ref{fig:Cago2_diagrams} as well. 
}
\label{fig:propagator}       
\end{center}
\end{figure}
The dressed $^{16}$O propagator for $l=1$ appearing in the intermediate state
in the diagrams (c), (d), (e), (f) and 
its diagrams are depicted in Fig.~\ref{fig:propagator}. 
The vertices and propagators are extracted from the effective Lagrangian,
and the $E1$ transition amplitudes are calculated including the initial 
Coulomb wavefunction and the Coulomb Green's function in the intermediate
states for the charged $\alpha$ and $^{12}$C propagation. 
Following the calculation procedure by Ryberg et al.~\cite{rfhp-epja14},
the $E1$ transition amplitudes are calculated as 
\bea
X^{(l=1)} &=& 
X_{a+b}^{(l=1)} 
+ X_{c+d}^{(l=1)} 
+ X_{e}^{(l=1)} 
+ X_{f}^{(l=1)} \,,
\eea
where the subscripts correspond to the diagrams 
in Fig.~\ref{fig:Cago2_diagrams}. 
Keeping the isospin-breaking terms, i.e., the exact masses of $\alpha$
and $^{12}$C, we have reported the expression of the amplitudes 
in Ref.~\cite{sa-prc19}.~\footnote{The order of the diagrams in the figure
has been altered, compared to those in Fig.~2 in Ref.~\cite{sa-prc19}. } 
The diagrams (c) and (d) contain the log divergence 
in the $r$-space integrals. 
A sharp cutoff is introduced in the $r$-space integral, 
and the log divergence is subtracted 
by the coefficient $h^{(1)}$ of the contact interaction in the diagram (f). 
The diagram (e) also diverges. The divergent term is regularized by 
the dimensional regularization in the $d=3-2\epsilon$ dimensional space,
and the divergent term, $1/\epsilon$, and some constant terms are 
subtracted by $h^{(1)}$. 
A value of the renormalized coefficient $h_R^{(1)}$ is fixed by fitting
to the experimental data. 
Even after the subtraction of the divergent terms,
the contribution of $X_{c+d}^{(l=1)}$ (as well as $X_e^{(l=1)})$ 
is a few orders of magnitude larger than the data, 
and it cancels with the $h_R^{(1)}$ term 
in $X_f^{(l=1)}$ when fitting to the data~\cite{sa-prc19}.   

The unnatural behavior of 
$X_{c+d}^{(l=1)}$, after subtracting the divergent terms,  
may be due to the
fact that (1) the assumption of the point-like particles
leads to the inclusion of the short-range contribution 
from the irregular functions
in the $r$-space integrals, 
and (2) the integral contains large quantities, 
such as $\gamma_0$ and $\kappa$, compared to the typical momentum scale $Q$.
Here $\gamma_0$ is the binding momentum of the ground state of $^{16}$O,
$\gamma_0 = \sqrt{2\mu B_0}= 200$~MeV: 
$\mu$ is the reduced mass of $\alpha$ and $^{12}$C and  
$B_0$ is the binding energy of the ground state of $^{16}$O.  
$\kappa$ is the inverse of the Bohr radius of $\alpha$ and $^{12}$C,
$\kappa = \alpha_E Z_\alpha Z_C \mu = 245$~MeV:
$\alpha_E$ is the fine structure constant, $\alpha_E= 1/137.036$,
and $Z_\alpha$ and $Z_C$ are the number of protons in $\alpha$ and
$^{12}$C, respectively. 
We choose the typical momentum scale as $Q=\sqrt{2\mu E_G}=41$~MeV. 
To suppress the short-range enhancement of the integral, 
in this work, 
we assume isospin symmetry in the photon vertices 
in the $E1$ transition amplitudes. 
Then, $X_e$ vanishes, 
and $X_{c+d}^{(l=1)}$ becomes finite in the $r$-space integration
upon expanding the spherical Bessel functions. 
(We will discuss the details later.) 
To compensate for the isospin breaking effect, we introduce a shape factor
of the $1_2^-$ resonant state of $^{16}$O in the $h^{(1)}$ term as
\bea
h^{(1)} \to h^{(1)} + c_{11} (E - E_{R(12)})\,,
\label{eq:c11}
\eea
where $E_{R(12)}$ is the resonant energy of the $1_2^-$ state of $^{16}$O,
and $c_{11}$ is a coefficient to be fitted to the data. 
We note that the contribution from $X_{a+b}^{(l=1)}$ to the $S_{E1}$ factor
is numerically tiny compared to the other amplitudes. 

The $E1$ transition amplitude from the diagrams (c) and (d) is calculated as
\bea
\vec{\epsilon}_{(\gamma)}^*\cdot \hat{p} X_{c+d}^{(l=1)} &=& 
-\Gamma_{c+d}^{(l=1)}(k,p) D_1(p) \Gamma^{(l=1)}_\alpha(p) \,,
\eea
where $\vec{\epsilon}^*_{(\gamma)}$ is the polarization vector 
of the outgoing photon, and $\hat{p}$ is the unit vector of the 
relative momentum $\vec{p}$ between $\alpha$ and $^{12}$C 
in the initial state in the center-of-mass frame. 
In addition, 
$\Gamma^{(l=1)}_\alpha(p)$ is the initial Coulomb wavefunction for $l=1$,
$D_1(p)$ is the dressed propagator for $l=1$, and $\Gamma^{(l=1)}_{c+d}(k,p)$
is the three-point photon vertex function. 
$p$ is the magnitude of the relative momentum, $p=|\vec{p}|$, 
and $k$ is the outgoing photon energy. 
The expressions of $D_1(p)$ and $\Gamma_\alpha^{(l=1)}$ can be found 
in the appendix in Ref.~\cite{sa-epja21}.~\footnote{We employ the opposite sign 
convention for $\Gamma_\alpha^{(l=1)}$ in this work.} 
$\Gamma_{c+d}^{(l=1)}(k,p)$ is obtained as 
\bea
\Gamma^{(l=1)}_{c+d}(k,p) &=& 
-i\vec{\epsilon}_{(\gamma)}^*\cdot \hat{p} 
\frac{1}{9\pi} y^{(0)} y^{(1)} \Gamma(1+\kappa/\gamma_0)
\Gamma(2+i\eta) 
\nnb \\ && \times p \int_0^\infty drr 
W_{-\kappa/\gamma_0,\frac12}(2\gamma_0r)\left[
	\frac{\mu Z_\alpha}{m_\alpha} j_0\left(
	\frac{\mu}{m_\alpha}kr
	\right)
	- \frac{\mu Z_C}{m_C} j_0\left(
	\frac{\mu}{m_C} kr
	\right)
	\right]
\nnb \\ && \times \left(
\frac{\partial}{\partial r} + \frac2r
\right)
\frac{W_{-i\eta,\frac32}(-2ipr)}{r}
\nnb \\ && 
-i\vec{\epsilon}_{(\gamma)}^*\cdot \hat{p} 
\frac{1}{9\pi} y^{(0)} y^{(1)} \Gamma(1+\kappa/\gamma_0)
\Gamma(2+i\eta) 
\nnb \\ && \times p \int_0^\infty drr 
W_{-\kappa/\gamma_0,\frac12}(2\gamma_0r)\left[
	\frac{\mu Z_\alpha}{m_\alpha} j_2\left(
	\frac{\mu}{m_\alpha}kr
	\right)
	- \frac{\mu Z_C}{m_C} j_2\left(
	\frac{\mu}{m_C} kr
	\right)
	\right]
\nnb \\ && \times \left(
\frac{\partial}{\partial r} - \frac1r
\right)
\frac{W_{-i\eta,\frac32}(-2ipr)}{r}
\,,
\label{eq:Gamma_c+d}
\eea
where 
$\eta$ is the Sommerfeld factor, $\eta = \kappa/p$, 
$\Gamma(z)$ is the gamma function, $W_{\mu,\nu}(z)$ is the Whittaker function,
and $j_l(x)$ are the spherical Bessel functions. 
We note that the second term in Eq.~(\ref{eq:Gamma_c+d}) 
was not included in our previous work; it appears as a higher-order term
in the expansion of the exponential function in terms of the spherical Bessel
functions. 

As discussed above, 
the isospin-breaking correction appears as
\bea
\frac{\mu Z_\alpha}{m_\alpha } - \frac{\mu Z_C}{m_C} &\simeq& 
-1\times 10^{-3}\,, 
\label{eq:ISBTerm}
\eea
in the photon vertex functions. 
The diagram (e) is proportional to this factor, 
and it is also obtained when $j_0(x)$ is expanded in the small $x$ limit
in Eq.~(\ref{eq:Gamma_c+d}) above. 
We now take the isospin symmetry limit for the factor, i.e., 
the masses are approximated as $\mu \simeq 3m_N$, $m_\alpha \simeq 4m_N$,
and $m_C \simeq 12 m_N$ where $m_N$ is the nucleon mass. 
Thus, the term in Eq.~(\ref{eq:ISBTerm}) vanishes 
(and $X_e^{(l=1)}$ vanishes as well), and 
the terms in Eq.~(\ref{eq:Gamma_c+d}) are expanded as 
\bea
\left[
	\frac{\mu Z_\alpha}{m_\alpha} j_0\left(
	\frac{\mu}{m_\alpha} kr
	\right)
	- \frac{\mu Z_C}{m_C} j_0\left(
	\frac{\mu}{m_C} kr
	\right)
	\right] &=& - \frac18(kr)^2 + \cdots\,,
\\
\left[
	\frac{\mu Z_\alpha}{m_\alpha} j_2\left(
	\frac{\mu}{m_\alpha} kr
	\right)
	- \frac{\mu Z_C}{m_C} j_2\left(
	\frac{\mu}{m_C} kr
	\right)
	\right] &=& \frac{1}{20}(kr)^2 + \cdots\,.
\eea
Due to the $r^2$ terms 
in the $r$-space integrals
we have the same order of magnitude 
of the $E1$ transition amplitudes as that of the experimental data. 
We rewrite $X_{c+d}^{(l=1)}$ in the isospin symmetry (IS) limit as
\bea
X_{c+d}^{(l=1)IS} &=& \frac{\Psi^{(l=1)IS}_{c+d}(k,p) \psi_\alpha^{(l=1)}(p)}{
	K_1(p) - 2\kappa H_1(p)}\,,
\eea
where $\psi_\alpha^{(l=1)}(p)$ is the initial Coulomb wavefunction, and 
$\Psi_{c+d}^{(l=1)}(k,p)$ is the three-point photon vertex function. 
They are given as
\bea
\psi_\alpha^{(l=1)}(p) &=& e^{i\sigma_1}\sqrt{\kappa^2+p^2}C_\eta\,,
\\
\Psi_{c+d}^{(l=1)IS}(k,p) &=& i \frac23 y^{(0)} 
\Gamma(1+\kappa/\gamma_0) \Gamma(2+i\eta) 
\gamma_0 p^3 k^2
\nnb \\ && 
\times \int_0^\infty dr r^4 e^{(-\gamma_0 + ip)r} 
U(1+\kappa/\gamma_0,2,2\gamma_0r) 
\nnb \\ && \times
\left\{\left[
	(3+i\rho)U(2+i\eta,4,-2i\rho) 
	+2i\rho (2+i\eta) U(3+i\eta, 5, -2i\rho)
	\right]
	\right.
	\nnb \\ && \left.
	- \frac25(i\rho) \left[
		U(2+i\eta,4,-2i\rho)
		+2 (2+ i\eta)U(3+i\eta,5,-2i\rho)
		\right]
	\right\}\,,
\eea
with $\rho = pr$ and 
\bea
C_\eta &=& \sqrt{
	\frac{2\pi\eta}{e^{2\pi\eta}-1}
}\,,
\eea
where $\sigma_1$ is the Coulomb phase shift for $l=1$,
and $U(a,b,z)$ is Kummer's $U$ function. 
The function $K_1(p)$ contains the three effective range parameters,
$r_1$, $P_1$, $Q_1$, and $-2\kappa H_1(p)$ is the Coulomb self-energy 
term for $l=1$.  We have
\bea
K_1(p) &=& \frac12 r_1 (\gamma_1^2 + p^2) 
+ \frac14P_1 (\gamma_1^4 - p^4)
+ Q_1 (\gamma_1^6 + p^6)
+ 2\kappa H_1(i\gamma_1)\,,
\\
H_1(p) &=& (\kappa^2 + p^2)H(\eta)\,,
\eea
where $\gamma_1$ is the binding momentum of the subthreshold $1_1^-$ state
of $^{16}$O, $\gamma_1 =\sqrt{2\mu B_1}$: $B_1$ is the binding energy of 
the $1_1^-$ state. One has
\bea
H(\eta) = \psi(i\eta) + \frac{1}{2i\eta} - \ln(i\eta)\,,
\eea
where $\psi(z)$ is the digamma function. 
The inverse of the propagator, $K_1(p) - 2\kappa H_1(p)$, vanishes 
at the binding momentum, $p=i\gamma_1$. 

From the diagram (f), we have the $E1$ transition amplitude for 
the contact interaction as 
\bea
X_f^{(l=1)} &=& \frac{\Psi_f^{(l=1)}\psi^{(l=1)}_\alpha(p)}{
	K_1(p) - 2\kappa H_1(p)
}\,,
\eea
with
\bea
\Psi_f^{(l=1)} = 6\pi y^{(0)} 
\left[h^{(1)} 
+ c_{11} (E - E_{R(12)})
\right]
\frac{Z_O}{m_O} \,,
\eea
where $Z_O$ is the number of protons in $^{16}$O.

The astrophysical $S_{E1}$ factor of $^{12}$C($\alpha$,$\gamma$)$^{16}$O 
is defined by 
\bea
S_{E1} = \sigma_{E1}(E)Ee^{2\pi\eta}\,,
\eea
where $\sigma_{E1}$ is  
the total cross section of the $E1$ transition of 
$^{12}$C($\alpha$,$\gamma$)$^{16}$O,
which is given as 
\bea
\sigma_{E1} &=& 
\frac{1}{2\pi}
\frac{\mu k}{p} 
\int\frac{d\Omega_{\hat{k}}}{4\pi}
\sum_{spin}|A^{(l=1)}|^2
= \frac{1}{3\pi}
\frac{\mu k}{p} 
|X^{(l=1)}|^2
\,.
\eea
Here,
the amplitude is written as
$A^{(l=1)} = \vec{\epsilon}_{(\gamma)}^*\cdot \hat{p} X^{(l=1)}$, 
and 
in the isospin symmetry limit, 
the $E1$ transition amplitude is effectively given by 
\bea
X^{(l=1)IS} &=& X_{c+d}^{(l=1)IS} + X_f^{(l=1)}\,. 
\eea
The photon energy $k$ is obtained as 
\bea
k &\simeq& E + B_0 - \frac{1}{2m_O}(E+B_0)^2 
\,.
\eea

\vskip 2mm \noindent
{\bf 4. Numerical results}

The $E1$ transition amplitudes derived in the previous section 
contain six parameters. 
Three of them appear in the function $K_1(p)$ as
the effective range parameters, $r_1$, $P_1$, $Q_1$, 
which are fitted to the phase shift 
data of the elastic $\alpha$-$^{12}$C scattering at low energies. 
(The first of the four coefficients, $C_n^{(l=1)}$ for $n=0,1,2,3$,  
in the effective Lagrangian is fixed by using the binding momentum 
of the subthreshold $1_1^-$ state of $^{16}$O~\cite{sa-prc18}.) 
The remaining three parameters, $y^{(0)}$, $h^{(1)}$, $c_{11}$ are
fitted to the experimental data of the $S_{E1}$ factor of 
$^{12}$C($\alpha$,$\gamma$)$^{16}$O. 

The three effective range parameters are fitted to the accurate phase 
shift data of the elastic $\alpha$-$^{12}$C scattering at the energies
below the $p$-$^{15}$N breakup threshold reported by 
Tischhauser et al.~\cite{tetal-prc09}, and we have~\cite{sa-prc23} 
\bea
r_1 = 0.415315 \ \ \textrm{fm}^{-1}\,,
\ \ \ 
P_1 = -0.574273\ \ \textrm{fm}\,,
\ \ \
Q_1 = 0.0203245 \ \ \textrm{fm}^3\,.
\eea
Two pole positions for the subthreshold $1_1^-$ state and 
the broad resonant $1_2^-$ state of $^{16}$O,
as well as the phase shift data for $l=1$ 
up to the $\alpha$ energy, $E_\alpha = 6$~MeV, 
are well described by the three parameters.  
Thus, the energy dependence of the $S_{E1}$ factor is mainly determined 
by that of the propagator. 
As discussed, it is necessary to introduce the two terms, $r_1$ and $P_1$, 
to subtract the large contributions from the self-energy term~\cite{sa-prc18}. 

The remaining three parameters, \{$y^{(0)}$, $h^{(1)}$, $c_{11}$\}, are fitted 
to the experimental data of the $S_{E1}$ factor 
of $^{12}$C($\alpha$,$\gamma$)$^{16}$O. 
We employ the same data set to which we fitted two parameters, 
\{$y^{(0)}$, $h_R^{(1)}$\}, in the previous work~\cite{sa-prc19}:
Dyer and Barnes (1974)~\cite{db-npa74},
Redder et al. (1987)~\cite{retal-npa87},
Ouellet et al. (1996)~\cite{oetal-prc96},
Roters et al. (1999)~\cite{retal-epja99},
Gialanella et al. (2001)~\cite{getal-epja01},
Kunz et al. (2001)~\cite{ketal-prl01},
Fey (2004)~\cite{f-04},
Makii et al. (2009)~\cite{metal-prc09},
and Plag et al. (2012)~\cite{petal-prc12}.
We perform the standard chi-square model fit in a Markov chain Monte Carlo
(MCMC) analysis using a python package, {\tt emcee}~\cite{MCMC}.  
We employ the data up to $E=3$~MeV where $E$ is the energy of the initial 
$\alpha$-$^{12}$C system in the center-of-mass frame, and the total number
of data points is $N=151$. 
\begin{table}
	\begin{center}
		\begin{tabular}{c|cc}
			& Prev work~\cite{sa-prc19} & This work \cr \hline 
			$y^{(0)}$ (MeV$^{-1/2}$) & 
			0.260(9) & 0.68(18) \cr
			$h_R^{(1)}$, $h^{(1)}$ (MeV$^2$) & 68.439(15) & 
			$-$0.738$^{+0.053}_{-0.032}$  \cr
			$c_{11}$ (MeV) & -- & $-$0.266$^{+0.013}_{-0.022}$ 
			\cr \hline
			$\chi^2/N$ & 1.73 & 1.58 \cr
			$S_{E1}$(0.3~MeV) (keV b) & 59$\pm 2$ & 
			89$\pm 8$ \cr \hline
		\end{tabular}
		\caption{
			Fitted values of the parameters.
			In the second column, the results in 
			the previous work~\cite{sa-prc19} are displayed, 
			and in the last column, those in the present work.
			In the second-to-last row, the chi-square values of the 
			fit are displayed where $N$ is the number of 
			the data points, $N=151$. 
			In the last row, 
			the estimates of the $S_{E1}$ factor 
			at $E_G=0.3$~MeV are displayed. 
		}
		\label{table:FittedParameters}
	\end{center}
\end{table}
In Table~\ref{table:FittedParameters}, the fitted values of the parameters
are displayed. In the second column, we display the results in the previous
work~\cite{sa-prc19}, and in the last column, the results in this work.
In the second-to-last row, the chi-square values of the fit are displayed,
and in the last row, the estimated values of the $S_{E1}$ factor at 
$E_G=0.3$~MeV are presented.  

In the previous work, 
the fitted parameters had smaller error bars than in this work
due to the different number of fitted parameters
(degrees of freedom):
two in the previous work versus three in this work.
We fitted the parameters to the same data sets, and the chi-squared values
changed from 1.73 to 1.58. This results in an approximately 50~\% larger 
value of the $S_{E1}$ factor at $E_G=0.3$~MeV with a three times larger
error bar, and we have
\bea
S_{E1}(0.3~\textrm{MeV}) = 89 \pm 8~\textrm{keV b}\,.
\eea

We fit $y^{(0)}$ to the data, while it could be related to the ANC of 
$\alpha$-$^{12}$C state for the ground state of $^{16}$O. 
This interpretation faces a difficulty because the ANC is defined as the 
amplitude of the wavefunction (the Whittaker function) 
of the $\alpha$-$^{12}$C bound state
in the asymptotic region outside the range of the nuclear potential. 
A typical range of the $\alpha$-$^{12}$C bound state
for the ground state is $\hbar c/\gamma_0\simeq 1$~fm, 
which is smaller than the size of the 
$^{16}$O ground state~\cite{sa-fbs24}. 
If we assume that the $^{16}$O ground state is a bound state of 
the $\alpha$ and $^{12}$C system,  
we obtain the ANC of the ground state of $^{16}$O as
$|C_b|_{01} = 32.6$ and 85~fm$^{-1/2}$ for the previous work and this
work, respectively. 
We have also deduced $|C_b|_{01}=45.5\pm 0.3~\textrm{fm}^{-1/2}$ 
from the elastic $\alpha$-$^{12}$C scattering data~\cite{sa-fbs24}.
(See Table 3 in Ref.~\cite{sa-fbs24} for the ANC of the ground state
of $^{16}$O in the literature.)
The coefficient of the shape factor $c_{11}$ may be related to the form factor,
or the radius of the reaction vertex, from the $1^-$ state to the $0_1^+$ state
of $^{16}$O emitting a photon, 
as $\langle r\rangle = \sqrt{3c_{11}/\mu h^{(1)}}\simeq 3.88$~fm. 
It may be a reasonable value for the reaction. 

\begin{figure}[t]
	\begin{center}
		\includegraphics[width=12cm]{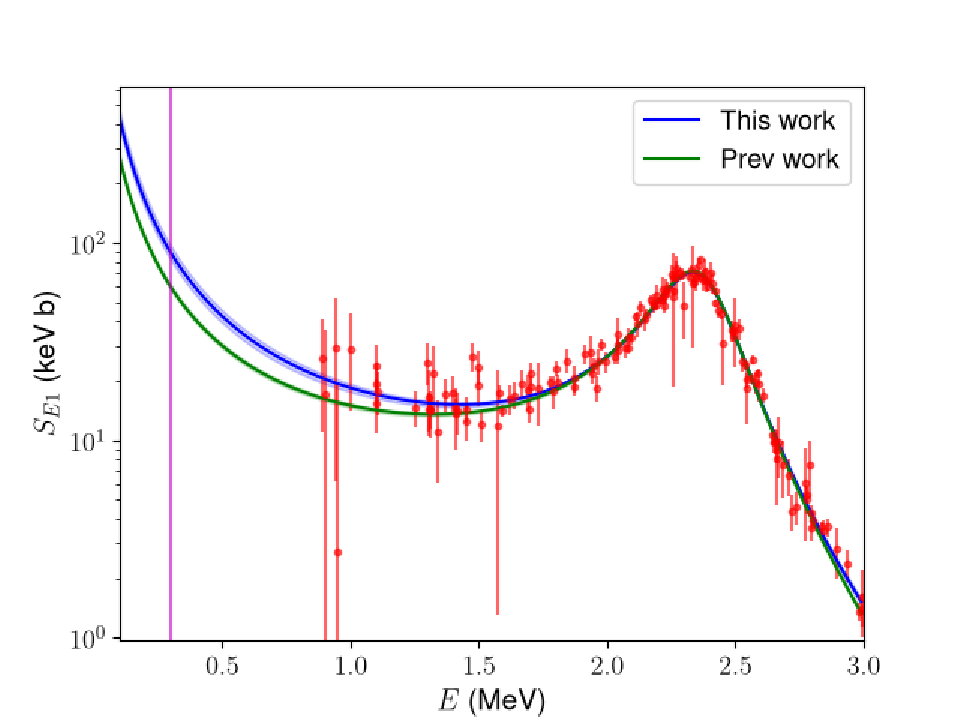}
	\end{center}
	\caption{$S_{E1}$ factor of $^{12}$C($\alpha$,$\gamma$)$^{16}$O 
	plotted as functions of the $\alpha$-$^{12}$C initial energy 
	in the center-of-mass frame. 
	The blue line represents this work,
	and the green line represents the previous work. 
	The shaded bands represent the 16th to 84th percentile intervals 
	plotted using the MCMC samples of the parameters. 
	A vertical line is displayed at the Gamow-peak energy,
	$E_G=0.3$~MeV. 
	Experimental data are included in the figure as well. 
	}
	\label{fig:SE1Plot}
\end{figure}
In Fig.~\ref{fig:SE1Plot}, we plot the $S_{E1}$ factor of 
$^{12}$C($\alpha$,$\gamma$)$^{16}$O as a function of 
the energy of the initial $\alpha$-$^{12}$C state in the center-of-mass
frame. A blue line with a band is the result of this work, and a green
line with a band is the result of the previous work. 
The bands of the lines are obtained as the 16th to 84th percentile 
intervals 
using the samples of the parameters in the MCMC analysis. 
A vertical line is plotted at $E_G=0.3$~MeV.
The experimental data are included in the figure as well. 
The difference between the previous work and this work appears 
at energies less than $E=1.6$~MeV. In this region, the error bars
of the data are still significant. 

\begin{table}
	\begin{center}
	\begin{tabular}{c| cc}
Reference & $S_{E1}$(0.3~MeV) (keV b) & 
		Method/Approach/Experiment 
		\cr \hline
deBoer et al.~\cite{detal-rmp17} & 86.3 & 
		Global $R$-matrix analysis 
		\cr
Kirsebom et al.~\cite{ketal-prl18} & 98 & 
		ANC($1_1^-$) from  $^{16}$N decay 
		\cr
Mondal et al.~\cite{metal-ijmpe21} & 79.2$\pm$ 26.6 & 
		ANCs from $^{12}$C($^{20}$Ne,$^{16}$O)$^{16}$O 
			\cr
		Nan et al.~\cite{netal-prc24} & $55.3\pm 9.0$ & 
		ANC($1_1^-$) from 
		$^{12}$C($^{11}$B,$^7$Li)$^{16}$O 
			\cr
		Potterveld et al.~\cite{petal-prc24} & $91.4\pm 11.7$ & 
			Bayesian analysis 
			\cr
Mukhamedzhanov~\cite{m-prc26} & 75.4, 93.2, 95.5 & 
Bayesian analysis of ANCs 
		\cr
Previous work~\cite{sa-prc19} & $59\pm 2$ & Cluster EFT (2-para fit) 
			\cr
This work & $89\pm 8$ & Cluster EFT (iso-sym \& 3-para fit)
			\cr \hline 
		\end{tabular}
		\caption{
			Comparison with the recent 
			$R$-matrix analyses   
			of the $S_{E1}$ factor 
			of $^{12}$C($\alpha$,$\gamma$)$^{16}$O 
			at $E_G=0.3$~MeV.  
			See Fig.~\ref{fig:SE1Comparison} as well. 
		}
		\label{table:SE1Comparison}
	\end{center}
\end{table}
In Table~\ref{table:SE1Comparison}, 
we summarize the recent estimates of the $S_{E1}$ factor 
of $^{12}$C($\alpha$,$\gamma$)$^{16}$O at $E_G=0.3$~MeV. 
The results in the works before 2017 are well summarized in Table IV
in Ref.~\cite{detal-rmp17}. 
The reported values of the $S_{E1}$ factor at $E_G$ 
are widely distributed, ranging from about 3 to 300 keV b. 
\begin{figure}[t]
	\begin{center}
		\includegraphics[width=10cm]{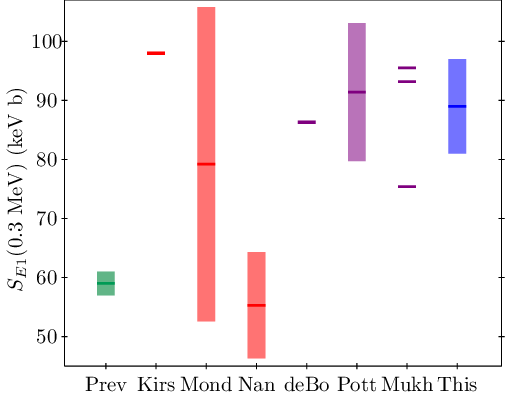}
	\end{center}
	\caption{Comparison of the estimates of $S_{E1}$ factor 
	at $E_G=0.3$~MeV. The values are quoted from 
	Prev (work)~\cite{sa-prc19}, 
	Kirs~\cite{ketal-prl18}, 
	Mond~\cite{metal-ijmpe21}, 
	Nan~\cite{netal-prc24}, 
	deBo~\cite{detal-rmp17}, 
	Pott~\cite{petal-prc24}, 
	Mukh~\cite{m-prc26}, 
	and This (work).
	Red bars (with bands) are from $^{16}$N beta decay
	and $\alpha$ transfer reactions, 
	and violet bars (with bands) are from $R$-matrix analyses. 
	Green and blue bars with bands are the previous and this work 
	within the cluster EFT. 
	See Table~\ref{table:SE1Comparison} as well. 
	}
	\label{fig:SE1Comparison}
\end{figure}
In Fig.~\ref{fig:SE1Comparison}, we compare the estimates of the 
$S_{E1}$ factor at $E_G$ listed 
in Table~\ref{table:SE1Comparison}. 
One can see that the estimates of the $S_{E1}$ factor at $E_G$ 
are converging to a range of approximately 
$S_{E1}(0.3~\textrm{MeV}) = 80$ to 100 keV b.  

\vskip 2mm \noindent
{\bf 5. Results and discussion}

In this work, we reinvestigated the $E1$ transition of 
$^{12}$C($\alpha$,$\gamma$)$^{16}$O within cluster EFT.
Because the $E1$ transition is highly suppressed between 
the initial and final isoscalar states, 
and large short-range contributions 
arise from the loop integrals in $r$-space, 
we suppressed the isospin-breaking terms in the photon vertices.
To compensate for the isospin breaking terms, we 
introduced a shape factor into the coefficient of the contact photon 
interaction. 
This yields the finite $E1$ transition amplitudes with
three parameters, \{$y^{(0)}$, $h^{(1)}$, $c_{11}$\}, 
which are fitted to 
the experimental $S_{E1}$-factor data of 
$^{12}$C($\alpha$,$\gamma$)$^{16}$O.
Extrapolating to the Gamow-peak energy $E_G=0.3$~MeV, 
we obtain $S_{E1}(0.3~\textrm{MeV})=89\pm 8$~keV b, 
which is about 50\% larger than our previous estimate.

In our previous work, 
a two-parameter fit using \{$y^{(0)}$,$h_R^{(1)}$\} yielded 
$S_{E1}(0.3~\textrm{MeV})=59\pm 2$~keV b
with a larger chi-square value, $\chi^2/N = 1.73$, 
compared to $\chi^2/N = 1.58$ in the present study. 
Thus, the primary difference between the two analyses lies in 
the number of the fitted parameters: 
two parameters were insufficient
to achieve a smaller chi-square value. The three-parameter fit
in the present work adequately reproduces the experimental $S_{E1}$ data, 
albeit with an uncertainty 
three times larger than that previously reported .
Furthermore, when we include a higher-order term, $c_{12}(E-E_{R(12)})^2$, 
in Eq.~(\ref{eq:c11}) and perform a four-parameter fit, 
the MCMC analysis fails to converge. 
This suggests that the precision of the current $S_{E1}$ data set 
is insufficient to 
constrain a fourth parameter in the fit. 
Nevertheless, it is remarkable that our estimate 
agrees well with the recently reported values of the $S_{E1}$ factor
at $E_G$ in the $R$-matrix analyses. 

We note that despite this good agreement with recent estimates,
some underlying details differ significantly, 
particularly the values of $y^{(0)}$. 
As discussed above, the definition of the ANC of the $\alpha$-$^{12}$C
state for the ground state of $^{16}$O is questionable.
Moreover, the $E1$ transition amplitudes are highly suppressed,
and if the isovector contribution from the $p$-$^{15}$N channel were
significant, the ANC of the $p$-$^{15}$N state for the ground
state of $^{16}$O could also affect the extrapolated $S_{E1}$ factor
at $E_G$. 
Consequently, the good agreement among different theoretical approaches 
may stem from the shared experimental $S_{E1}$ data set.
New low-energy $S_{E1}$ factor measurements would therefore 
either confirm or alter this consensus. 
In this regard, new data on the $S$ factor 
of $^{12}$C($\alpha$,$\gamma$)$^{16}$O 
are crucial, for example, from the JUNA collaboration,
where the direct underground measurement 
of the $^{12}$C($\alpha$,$\gamma$)$^{16}$O cross section was carried out
at the center-of-mass energies of 552.5, 582.5 and 
612.5~keV~\cite{JUNA1,JUNA2}.

\vskip 2mm \noindent
{\bf Acknowledgements}

This work was supported by the National Research Foundation grant,
funded by the Korean government's Ministry of Science and ICT
(Grant No. RS-2025-16065411).


\vskip 3mm \noindent
\begin{thebibliography}{99}

	\bibitem{f-rmp84}
		W.~A. Fowler,
		Experimental and theoretical nuclear astrophysics:
		the quest for the origin of the elements,
		Rev. Mod. Phys. \textbf{56}, 149 (1984). 

	\bibitem{rr-88}
		C.~E. Rolfs and W.~S. Rodney,
		Cauldrons in the Cosmos,
		The University of Chicago Press, Chicago and London (1988). 

	\bibitem{i-15}
		C. Iliadis,
		Nuclear Physics of Stars, 
		Second, Revised and Enlarged Edition,
		Wiley-VCH, Weinheim, Germany (2015). 

	\bibitem{j-16}
		J. Jos\`{e}, Stellar Explosions, 
		Hydrodynamics and Nucleosynthesis,
		CRC Press, Boca Raton, Florida (2016). 

	\bibitem{detal-rmp17}
		R.~J. deBoer et al.,
		The $^{12}$C($\alpha$,$\gamma$)$^{16}$O reaction and
		its implications for stellar helium burning,
		Rev. Mod. Phys. \textbf{89}, 035007 (2017).

	\bibitem{aetal-na26}
		F. Antonini et al.,
		Gravitational-wave constraints on the pair-instability
		mass gap and nuclear burning in massive stars,
		Nat. Astron. \textbf{10}, 1049 (2026). 

	\bibitem{sa-prc19}
		S.-I. Ando,
		$S_{E1}$ factor of radiative $\alpha$ capture on $^{12}$C
		in cluster effective field theory,
		Phys. Rev. C \textbf{100}, 015807 (2019). 

	\bibitem{sa-cpc25}
		S.-I. Ando,
		Fixing effective range parameters 
		in elastic $\alpha$-$^{12}$C scattering:
		Impact on resonant $2_4^+$ state of $^{16}$O
		and $S_{E2}$ factor of $^{12}$C($\alpha$,$\gamma$)$^{16}$O,
		Chin. Phys. C \textbf{49}, 094107 (2025).

	\bibitem{w-physica79}
		S. Weinberg,
		Phenomenological Lagrangians,
		Physica A \textbf{96}, 327 (1979).

	\bibitem{bkm-ijmpe95}
		V. Bernard, N. Kaiser, U.-G. Mei\ss ner,
		Chiral dynamics in nucleons and nuclei,
		Int. J. Mod. Phys. E \textbf{4}, 193 (1995). 

	\bibitem{hkvk-rmp20}
		H.-W. Hammer, S. K\"onig, U. van Kolck, 
		Nuclear effective field theory: Status and perspectives,
		Rev. Mod. Phys. \textbf{92}, 025004 (2020). 

	\bibitem{sa-epja21}
		S.-I. Ando,
		Cluster effective field theory and nuclear reactions,
		Eur. Phys. J. A \textbf{57}, 17, (2021). 

	\bibitem{ips-prc24}
		E.~J. In, T.-S. Park, Y.-H. Song,
		Elastic $p$-$^{12}$C scattering calculations using
		a cluster effective field theory,
		Phys. Rev. C \textbf{109}, 054622 (2024).

	\bibitem{tis-2609}
		T.-S. Park, E. In, Y.-H. Song,
		Radiative proton capture on $^{12}$C in cluster effective 
		field theory,
		arXiv:2609.39881 (2026). 

	\bibitem{sao-sm22}
		S. Son, S.-I. Ando, Y. Oh,
		Determination of astrophysical $S$ factor for 
		$^{15}$N($p$,$\gamma$)$^{16}$O within effective field
		theory,
		New Physics: Sae Mulli, \textbf{72}, 291 (2022). 

	\bibitem{sao-prc22}
		S. Son, S.-I. Ando, Y. Oh,
		Radiative proton capture on $^{15}$N within effective field
		theory,
		Phys. Rev. C \textbf{106}, 055807 (2022). 

	\bibitem{sa-2607}
		S.-I. Ando,
		$S$ matrices of elastic $n$-$^{16}$O scattering at low 
		energies in cluster effective field theory,
		arXiv:2607.04836 (2026).

	\bibitem{sa-prc26}
		S.-I. Ando,
		$S$ factor of $^{13}$C($\alpha$,$n$)$^{16}$O at low energies
		in cluster effective field theory,
		Phys. Rev. C \textbf{114}, 055802 (2026). 

	\bibitem{sa-epja16}
		S.-I. Ando,
		Elastic $\alpha$-$^{12}$C scattering at low energies
		in cluster effective field theory,
		Eur. Phys. J. A \textbf{52}, 130 (2016).

	\bibitem{sa-prc18}
		S.-I. Ando,
		Elastic $\alpha$-$^{12}$C scattering at low energies
		with the bound states of $^{16}$O in effective field theory,
		Phys. Rev. C \textbf{97}, 014604 (2018). 

	\bibitem{sa-prc23}
		S.-I. Ando,
		$S$ matrices of elastic $\alpha$-$^{12}$C scattering 
		at low energies in effective field theory,
		Phys. Rev. C \textbf{107}, 045808 (2023). 

	\bibitem{mpha-prc26}
		M.-H. Mun, J. Park, C.~H. Hyun, S.-I. Ando,
		Analysis of elastic $\alpha$-$^{12}$C scattering with
		global optimization in the cluster effective field theory,
		Phys. Rev. C \textbf{113}, 034609 (2026).

	\bibitem{pma-2608}
		J. Park, M.-H. Mun, S.-I. Ando,
		Joint cluster-EFT analysis of $^{16}$N $\beta$-delayed
		$\alpha$ spectra and $\alpha$-$^{12}$C scattering,
		arXiv:2608.25252 (2026).

	\bibitem{sa-npa25}
		S.-I. Ando,
		Radiative $\alpha$ capture on $^{12}$C in cluster effective 
		field theory: Short review,
		Nucl. Phys. A \textbf{1060}, 123108 (2025). 

	\bibitem{aetal-plb04}
		S.-i. Ando et al., 
		Neutron beta decay in effective field theory,
		Phys. Lett. B \textbf{595}, 250 (2004). 

	\bibitem{rfhp-epja14}
		E. Ryberg, C. Forss\'en, H.-W. Hammer, L. Platter,
		Constraining low-energy proton capture on beryllium-7
		through charge radius measurements,
		Eur. Phys. J. A \textbf{50}, 170 (2014). 

	\bibitem{tetal-prc09}
		P. Tischhauser et al., 
		Measurement of elastic $^{12}$C+$\alpha$ scattering:
		Details of the experiment, analysis, and discussion of
		phase shifts,
		Phys. Rev. C \textbf{79}, 055803 (2009). 

	\bibitem{db-npa74}
		P. Dyer and C. Barnes,
		The $^{12}$C($\alpha$,$\gamma$)$^{16}$O reaction and
		stellar helium burning,
		Nucl. Phys. A \textbf{233}, 495 (1974). 

	\bibitem{retal-npa87}
		A. Redder et al.,
		The $^{12}$C($\alpha$,$\gamma$)$^{16}$O cross section
		at stellar energies,
		Nucl. Phys. A \textbf{462}, 385 (1987).

	\bibitem{oetal-prc96}
		J.~M.~L. Ouellet et al.,
		$^{12}$C($\alpha$,$\gamma$)$^{16}$O cross section 
		at stellar energies,
		Phys. Rev. C \textbf{54}, 1982 (1996).

	\bibitem{retal-epja99}
		G. Roters, C. Rolfs, F. Strieder, H.~P. Trautvetter,
		The E1 and E2 capture amplitudes 
		in $^{12}$C($\alpha$,$\gamma_0$)$^{16}$O,
		Eur. Phys. J. A \textbf{6}, 451 (1999).

	\bibitem{getal-epja01}
		L. Gialanella et al.,
		The E1 capture amplitude 
		in $^{12}$C($\alpha$,$\gamma_0$)$^{16}$O,
		Euro. Phys. J. A \textbf{11}, 357 (2001). 

	\bibitem{ketal-prl01}
		R. Kunz et al.,
		$^{12}$C($\alpha$,$\gamma_0$)$^{16}$O:
		The key reaction in stellar nucleosynthesis,
		Phys. Rev. Lett. \textbf{86}, 3244 (2001).

	\bibitem{f-04}
		M. Fey,
		Ph.~D. thesis (Universitat Stuttgart) (2004).

	\bibitem{metal-prc09}
  		H. Makii et al., 
		E1 and E2 cross sections of the 
		$^{12}$C($\alpha$,$\gamma_0$)$^{16}$O
		reaction using pulsed $\alpha$ beams,
		Phys. Rev. C \textbf{80}, 065802 (2009).

	\bibitem{petal-prc12}
		R. Plag et al.,
		$^{12}$C($\alpha$,$\gamma$)$^{16}$O studied with the 
		Karlsruhe $4\pi$ BaF$_2$ detector,
		Phys. Rev. C \textbf{86}, 015805 (2012). 

	\bibitem{MCMC}
		D. Foreman-Mackey et al.,
		{\tt emcee:} The MCMC Hammer,
		Publ. Astron. Soc. Pac. \textbf{125}, 306 (2013). 

	\bibitem{sa-fbs24}
		S.-I. Ando,
		ANCs of the bound states of $^{16}$O deduced from 
		elastic $\alpha$-$^{12}$C data,
		Few-Body Syst. \textbf{65}, 7 (2024).
		
	\bibitem{ketal-prl18}
		O.~S. Kirsebom et al.,
		First accurate normalization of the $\beta$-delayed 
		$\alpha$ decay of $^{16}$N and implications for the 
		$^{12}$C($\alpha$,$\gamma$)$^{16}$O astrophysical 
		reaction rate,
		Phys. Rev. Lett. \textbf{121}, 142701 (2018). 

	\bibitem{metal-ijmpe21}
		A.~K. Mondal et al., 
		$^{12}$C($^{20}$Ne,$^{16}$O)$^{16}$O $\alpha$-transfer 
		and astrophysical $S$-factors at 300~keV,
		Int. J. Mod. Phys. E \textbf{30}, 2150039 (2021). 

	\bibitem{netal-prc24}
		W. Nan et al.,
		New determination of the astrophysical $S_{E1}$ factor
		of the $^{12}$C($\alpha$,$\gamma$)$^{16}$O reaction 
		via $^{12}$C($^{11}$B,$^7$Li)$^{16}$O transfer reaction,
		Phys. Rev. C \textbf{109}, 045808 (2024). 

	\bibitem{petal-prc24}
		D.~H. Potterveld et al., 
		$^{16}$O($e$,$e'\alpha$)$^{12}$C measurements and the 
		$^{12}$C($\alpha$,$\gamma$)$^{16}$O astrophysical 
		reaction rate,
		Phys. Rev. C \textbf{110}, 03809 (2024). 

	\bibitem{m-prc26}
		A.~M. Mukhamedzhanov, 
		Bayesian framework for the 
		$S_{E1}(300~\textrm{keV})$-factors 
		for $^{12}$C($\alpha$,$\gamma$)$^{16}$O from 
		subthreshold and ground-state asymptotic normalization 
		coefficients,
		Phys. Rev. C \textbf{113}, 025803 (2026). 

	\bibitem{JUNA1}
		W. Liu (JUNA Collaboration),
		Progress of underground nuclear astrophysics JUNA,
		Nucl. Phys. A \textbf{1060}, 123112 (2025). 

	\bibitem{JUNA2}
		W. Liu et al.,
		Progress of the Jinping Underground Nuclear
		Astrophysics (JUNA) Experiment Platform,
		Annu. Rev. Nucl. Part. Sci. \textbf{75}, 271 (2025). 

\end{thebibliography}
\end{document}